\documentclass[conference,onecolumn]{IEEEtran}
\IEEEoverridecommandlockouts

\usepackage{cite, ulem}
\usepackage{algorithmic}
\usepackage{graphicx}
\usepackage{textcomp}
\usepackage{xcolor}
\usepackage[utf8]{inputenc}
\usepackage{amsmath,amssymb,amsfonts,amsthm}
\usepackage{microtype}
\usepackage{comment}
\def\BibTeX{{\rm B\kern-.05em{\sc i\kern-.025em b}\kern-.08em
    T\kern-.1667em\lower.7ex\hbox{E}\kern-.125emX}}
\newtheorem{theorem}{Theorem}
\newtheorem{lemma}{Lemma}
\newtheorem{definition}{Definition}

\usepackage{enumitem}
\usepackage{tikz}
  
\newcommand{\E}[1]{\mathsf{E}\left[{#1}\right]}   

\newcommand{\eqdef}{\,\hat{=}\,}

\newcommand{\IAF}[1]{\textcolor{magenta}{#1}}

\theoremstyle{plain}

\def\BibTeX{{\rm B\kern-.05em{\sc i\kern-.025em b}\kern-.08em
    T\kern-.1667em\lower.7ex\hbox{E}\kern-.125emX}}
    
\begin{document}
\title{On the Optimal Reconstruction Alphabet in the Rate-Distortion Problem for a Cauchy Fidelity}

 \author{%
 \IEEEauthorblockN{
 Karim Ezzeddine, 
 Jihad Fahs and 
 Ibrahim Abou-Faycal}
\IEEEauthorblockA{\textit{Department of Electrical and Computer Engineering} \\
  \textit{American University of Beirut}, Beirut, Lebanon \\
  khe15@mail.aub.edu, Jihad.Fahs@aub.edu.lb, Ibrahim.Abou-Faycal@aub.edu.lb} }
\maketitle
\begin{abstract}
Determining the exact rate-distortion function is intractable for most source distributions, making the Shannon Lower Bound (SLB) fundamental in establishing performance limits. 
Under a logarithmic-type of fidelity measure named the ``Cauchy" fidelity, we prove that the optimal reconstruction distribution is continuous only if the source contains a Cauchy component of minimal scale, in which case the SLB is met with equality. For sources without such a component, the reconstruction alphabet is necessarily discrete. Moreover, its number of mass points is finite for sources with finite  moments.   
\end{abstract}

\section{Introduction}
In the rate-distortion problem, also known as lossy source coding, the rate-distortion function $R(D)$ is the infimum of achievable rates $R$ when compressing a source $X$ under a specific distortion measure $d(\cdot,\cdot)$ with a maximum allowed expected distortion $D$. In 1959, Shannon showed that for Independent and Identically Distributed (IID) sources \cite{shannon1959coding},
\begin{equation}
    \label{eq:rd}
    R(D) = \phi_X(D) \triangleq \inf_{q(y|x) : \E{d(X,Y)} \leq D} I(X;Y),
\end{equation}
where 
\begin{equation*}
    I(X;Y) \triangleq \iint p(x)q(y|x) \log \left( \frac{q(y|x)}{q(y)} \right) dx \, dy,
\end{equation*}
denotes the mutual information between $X$ and $Y$ and the expected value of $d(X,Y)$ is taken with respect to $q(y|x)p(x)$.
As such, the problem of determining $R(D)$ is equivalent to determining the optimal output distribution
\[
q^*(y) = \int p(x) q^*(y|x) \, dx,
\]
where $q^*(y|x)$ achieves \eqref{eq:rd}.

It is a justified belief that explicitly computing $R(D)$ is a difficult problem. In fact, pairs of sources and distortion measures for which $R(D)$ has been explicitly determined are few~\cite{shannon1959coding, karimRD, watanbeRD,verduLaplace,verdu}. 
 We point out two relevant points when it comes to computing $R(D)$:
\begin{itemize}
\item Shannon also developed a general rate lower bound for difference-based distortion measures~\cite{shannon1959coding, berger1971rate}, well-known as the Shannon Lower Bound (SLB) and denoted $R_L(D)$ hereafter. The SLB  provides a tractable and smooth analytical lower limit to the rate distortion function. However, its tightness relies heavily on both the source distribution and the considered distortion measure. 

\item When the SLB is not tight, knowing whether $q^*(y)$ has a discrete, continuous, or mixed support can naturally make numerical approximations of $R(D)$ - by using, for example, the well-known Blahut--Arimoto algorithm \cite{blahut1972computation}- much simpler and significantly faster than other classical numerical optimization routines.
\end{itemize}

It is rather commonly accepted that the output random variable that results from solving the rate-distortion problem for a continuous-amplitude
source is usually discrete~\cite{Berger1998LossySC}. Nevertheless, formal verification of such a statement remain precarious. For the traditional squared-error distortion measure, Rose demonstrated in~\cite{rose2002mapping} that for any source whose reproduction distribution is continuous, $R(D)$ necessarily achieves the SLB with equality. Consequently, whenever the SLB is not achieved with equality, the support of the optimal reconstruction distribution must be discrete. Later, Watanabe~\cite{watanabeDiscrete} established analogous results for the Itakura--Saito distortion measure, where the \textit{Gamma} distribution plays a role similar to that of the \textit{Gaussian} under Mean-Squared Error (MSE) distortion.

In this paper, we extend this analytical framework to the analysis of the rate distortion problem, where the single-letter representation fidelity at level $D > 0$ is given by the negative logarithm of the Cauchy probability density function (PDF) and is called the  \textit{Cauchy} fidelity measure, a function of the difference
\begin{equation*}
\label{eq:cauchyDistortion}
    d(x, y, D) \triangleq -\log \left[ \frac{1}{\pi \left[ 1 + \left( \frac{x-y}{D} \right)^2 \right]} \right] = d(x - y, D) .
\end{equation*}

We note that the use of distribution-matched, logarithmic-based fidelity criteria has been numerously
considered in the literature under related setups in the context of data-efficient,  privacy-preserving~\cite{IsikWeissman2022} and semantic~\cite{yadav2026} lossy source coding.

Throughout this work, we use the following definition.
\begin{definition}
\label{def:caucomp}
A source $X$ is said to contain a Cauchy component of scale $D$ if and only if $X \overset{d}{=} U + Z$, where $Z \sim \mathcal{C}(0,D)$ is {\em independent\/} of $U$.
\end{definition}
Under a suitably chosen constraint on $\text{E}[d(X,Y,D)]$, we show that the \textit{Cauchy} source plays a role similar to that of the  \textit{Gaussian} and \textit{Gamma} distributions for the MSE and Itakura--Saito distortions, respectively. Explicitly, we show that when the source does not contain a Cauchy component of scale $D$, the representation variable is discrete under the chosen constraint. The finiteness of the number of mass points is guaranteed for sources with finite moments of all orders.  
  



\section{Problem Formulation and Related Results}

Let $X \sim \mathcal{C}(\mu,\gamma)$ be a Cauchy random variable with scale parameter $\gamma > 0$ and location parameter $\mu \in \mathbb{R}$, defined by the PDF:
\begin{equation*}
\label{eq:CauchyPDF}
    p_X(x) \triangleq \frac{1}{\pi} \left[ \frac{\gamma}{\gamma^2 + (x - \mu)^2} \right]. 
\end{equation*}
Whenever $X \sim \mathcal{C}(0,1)$, we say it is \textit{standard Cauchy} and denote its distribution by $\mathcal{C}_1$ with differential entropy $h(\mathcal{C}_1) = \log (4 \pi)$.

\subsection{The distortion constraint}

Throughout this work, we consider a source $X$ such that $\E{\log(1 + |X|)} < \infty$ which we desire to encode. The distortion constraint between $X$ and its reconstruction $Y$ is given by:
\begin{equation}
    \label{eq:ourdconstraint}
    \E{ d(X - {Y},D) } \leq h(\mathcal{C}_1).
\end{equation}

Our main objective in this work is to characterize the support of the optimal reproducing variable $Y$ in this setup, i.e. for the information rate-distortion function $R(D)$ given by: 
\begin{equation}
    \label{eq:problem}
    R(D) = \underset{\substack{q_{{Y}|X}: \\ \E{d(X-Y,D)} \leq h(\mathcal{C}_1)}}{\inf} I\left(X;{Y}\right).
\end{equation}

\subsection{$R(D)$ for Cauchy source}
First in~\cite{fahs2017information}, and later in~\cite{verdu}, the notion of \textit{strength} $s(\cdot)$ was introduced. The rate distortion problem of a Cauchy source $X$ under a corresponding strength constraint on the blocklength-$n$ source code of the form \(\frac{1}{n} \sum_{k=1}^{n} s(X_k -{Y}_k) \leq D\), has been studied by the authors in~\cite{karimRD}. Moreover, the following equivalence was established
\begin{equation}
\label{eq:equivalence}
    s(X - Y) \leq D \iff \E{d(X-Y,D)} \le h(\mathcal{C}_1).
\end{equation}

We recall the following result~\cite{karimRD}:

\begin{theorem}
Whenever $X \sim \mathcal{C}(0,\gamma_X)$, 
\begin{equation}
\label{eq:cauchyRD}
    R(D) = \hspace{-9pt} \underset{\substack{q_{{Y}|X}: \\ \E{d(X-Y,D)} \le h(\mathcal{C}_1)}}{\inf} \hspace{-9pt}
    I\left(X;{Y}\right) = \max \!\left\{ \log \left[ \frac{\gamma_X}{D} \right], \, 0 \right\}
\end{equation}
and is achieved by $Y \sim \mathcal{C}(0,\gamma_X - D)$. 
\label{th:RDCauchy}
\end{theorem}

\subsection{The Variational Equations}
It is apparent from \eqref{eq:rd} that computing $R(D)$ is a convex optimization problem. As such, it is natural to attempt at solving it via calculus of variations, as was comprehensively done by Berger \cite[Chapter 4]{berger1971rate}. 
As mentioned earlier, in most of the cases it is hard to find $R(D)$ explicitly, but we can nevertheless still characterize the optimal output distribution that achieves $R(D)$ via the following theorem. 
\begin{theorem}\cite[Theorem 4.2.2]{berger1971rate}
\label{def:Berger}
A transition probability assignment $q^*(y|x)$ yields a point on $R(D)$ if and only if there exists a probability density $q(y)$, a value of $\nu \le 0$, and a subset $V$ of the real line such that
\begin{enumerate}[label=\alph*.]
    \item \raggedright $q^*(y|x) = \lambda(x)q(y)e^{\nu d(x,y)}$, where $\lambda(x) \triangleq \left[ \int q(y) e^{\nu d(x,y)} \, dy \right]^{-1}$.
    \item $q(y) > 0$ for $y \in V$, and $q(y) = 0$ for $y \notin V$.
    \item $c(y) \triangleq \int \lambda(x) p(x) e^{\nu d(x,y)} \, dx \left\{ \begin{array}{ll} = 1, \quad & y \in V \\ \le 1 & y \notin V\end{array}\right.$.
\end{enumerate}
\end{theorem}

\noindent
\textbf{\textit{Some comments:}} 
\begin{itemize}
    \item This theorem gives the necessary and sufficient conditions that characterize an optimal transition probability assignment $q^*(y|x)$ in \eqref{eq:rd}.
In this derivation, the solution is parameterized in terms of the parameter $\nu$, which represents the Lagrange multiplier for the constraint on the average distortion. The parametric equations are given by: 
\begin{equation*}
    D_\nu = \int \int dx  dy  \,\lambda(x) p(x)\, q^*(y) e^{\nu d(x,y)} d(x,y)
\end{equation*}
\begin{equation*}
    \label{eq:paramR}
    R_\nu = \nu D + \int dx \, p(x) \log \lambda(x),
\end{equation*}
with the derivative $R'(D_\nu)$ at $D_\nu$ being $R'(D_\nu) = \nu$.
\item However, and as previously mentioned,  the distortion measure $d(x-y,D)$ is different as it already contains $D$. As such, the parameter $\nu$ does not match the slope of the $R(D)$ curve as is in the standard case. Nevertheless, the equations presented in Theorem~\ref{def:Berger} remain valid. 
\item We note that whenever $X \sim \mathcal{C}(0,\gamma_X)$, one can choose $\nu = -1$, $V = \mathbb{R}$, and $q_Y \overset{d}{=} Y \sim \mathcal{C}(0,\gamma_X - D)$ and show that all the conditions of Theorem~\ref{def:Berger} are satisfied, thus corroborating the results of Theorem~\ref{th:RDCauchy}.
\end{itemize}

\subsection{The Shannon Lower Bound}
We state the conditions on the source distribution for its rate distortion function to achieve the SLB with equality. We then characterize the class of sources with such a property under $d(x-y,D)$. 
\begin{theorem} \cite[Theorem 4.3.1]{berger1971rate} \label{th:SLB}
Given any source $X$ and $\nu \le 0$, $R(D_\nu)$ is equal to the SLB if and only if 
we can write:
\begin{equation*}
    p(x) = \int_{-\infty}^{\infty} q(y)\,r_\nu(x-y) \, dy,
\end{equation*}
where $q(y)$ represents the optimal distribution on the reconstruction alphabet and 
\begin{equation*}
    r_\nu(t) = \frac{e^{\nu d(t)}}{\int_{-\infty}^{\infty} e^{\nu d(u)} \, du}.
\end{equation*}
\end{theorem}
The following Lemma will be useful in proving our main result.
\begin{lemma} 
The Shannon Lower Bound for the rate-distortion function $R(D)$ given in~\eqref{eq:problem} for the source $X \sim p(x)$ is 
\begin{equation}
    \label{eq:cauchyslb}
    R_L(D) = h(p) - \log(4\pi) - \log D.
\end{equation}
Moreover, this bound is achievable with equality if and only if $X$ contains a Cauchy component of scale $D$.
\label{lem:lemCauchySLB}
\end{lemma}

\begin{proof}
First, we recall from \cite[Section 4.3]{berger1971rate} that the SLB for difference distortion measures is given by:
\begin{equation}
    \label{eq:slb}
    R_L(D) = h(p) - \max_{q \in Q_D} h(q),
\end{equation}
where $\mathcal{Q}_D  = \left\{\text{PDF's}\,\,q(\cdot): \int d(x,D) q(x) \, dx \leq h(\mathcal{C}_1) \right\}$. 

Using the equivalence in~\eqref{eq:equivalence}, we rewrite~\cite[Theorem 1]{fahs2017information} in terms of the set $\mathcal{Q}_D$. 

\begin{lemma}
\label{lemma:max_entropy}
Let $A > 0$. 
Then
\[
q_A^* \, \triangleq \, \arg\max_{q \in \mathcal{Q}_A} h(q),
\]
is the probability distribution of $\mathcal{C}(0,A)$. Moreover it is the unique solution with a maximum entropy value of $\log(4\pi) + \log A$.
\end{lemma}

Applying Lemma~\ref{lemma:max_entropy} we have 
\begin{equation*}
    \max_{q \in \mathcal{Q}_D} h(q) = \log(4\pi) + \log(D), 
\end{equation*}
and hence equation~\eqref{eq:slb} becomes
\begin{equation*}
    R_L(D) =  h(p) - \log(4\pi) - \log D,
\end{equation*}
which proves the first part. Equality in the SLB holds if and only if the error $Z=X-Y$ is independent of $Y$ and has the unique entropy-maximizing distribution $\mathcal{C}(0,D)$ given in Lemma~\ref{lemma:max_entropy}. Equivalently, $X\overset{d}{=}Y+Z$, where $Z \sim \mathcal{C}(0,D)$ is independent of $Y$, concluding the proof of the second part.
\end{proof}

\section{Characterization of the Support of the Optimal Reconstruction Distribution}

In this section, we state and prove our main result. Unless stated otherwise, the quantities 
$q^*(y|x), \lambda(x), q(y)$ and $c(y)$ are the ``optimal" quantities as described in Theorem~\ref{def:Berger}. We start with a technical lemma. 

\begin{lemma}
Let $0 < \epsilon < D$ and define $\mathcal{S}_\epsilon = \{z \in \mathbb{C}: |\Im(z)| < \epsilon\}$ a horizontal strip in the complex plane. Consider $c(y) = \int dx\,p(x) \lambda(x) e^{\nu d(x,y,D)}$ for some $\nu \leq 0$ as defined in Theorem~\ref{def:Berger} and let $c(z)$ be its complex extension to $\mathcal{S}_\epsilon$. Then, whenever $p(x)$ is upper-bounded, $c(z)$ is analytic on $\mathcal{S}_\epsilon$. 
\end{lemma}

\begin{proof}
We start by taking the complex extension $c(z)$ of $c(y)$. To this end, define 
\begin{equation*}
    w(z) \triangleq \pi\left[1+\left(\frac{z}{D}\right)^2\right]  \,\, \&  \,\,
    g_\nu(z) \triangleq 
    w(z)^{\nu} = e^{\nu\log\left(w(z)\right)}.
\end{equation*}

Note first that $\forall z \in S_\epsilon$, $\forall x \in \mathbb{R}$, we have $w(x-z) \in \mathbb{C} \setminus (-\infty, 0]$. Combined with the fact that $w(z)$ is polynomial and therefore entire, this implies that $g_\nu(x-z)$ is analytic on $S_\epsilon$.

We extend the analyticity property from $g_\nu(x - z)$ to the integral function 
\[
c(z) = \int_{-\infty}^{\infty} dx\,p(x)\lambda(x) g_\nu(x-z),
\]
via the following theorem which we state for completeness. 
\begin{theorem}\cite[Theorem 1.6.4: Weak Vitali-Porter]{normalFamilies}
    If $\{f_n\}$ is a locally bounded sequence of analytic functions on a domain $\Omega$ such that $\lim_{n \to \infty} f_n(z) = f(z) \in \mathbb{C}$, for each $z \in \Omega$, then $f_n \to f$ uniformly on compact subsets of $\Omega$ and $f$ is analytic on $\Omega$.\
    \label{th:VP}
\end{theorem}

To apply Theorem~\ref{th:VP}, define
\begin{equation*}
    c_n(z) \triangleq \int_{-n}^{n} p(x)\lambda(x) g_\nu(x-z) \, dx.
\end{equation*}

We prove first that the $\{c_n(z)\}_n$ are analytic. Since both $p(x)$ and $\lambda(x)$ (essentially a Lagrange multiplier for the constraint that normalizes $q^*(y|x)$ to be a valid PDF for every $x$) are bounded on compact subsets of $\mathbb{R}$ (one can establish that $\lambda(x)$ is continuous in $x$ by a dominated convergence theorem argument),
then $p(x)\lambda(x)g_\nu(x-z)$ is analytic for all $z \in S_\epsilon$ and $x \in [-n,n]$. Consider a closed contour $\Gamma \subseteq S_\epsilon$ and notice that: 
\begin{align*}
    \label{eq:Moreraa}
    \oint_\Gamma c_n(z) \, dz 
    &= \oint_\Gamma \left( \int_{-n}^{n} p(x)\lambda(x) g_s(x - z) \, dx \right) dz \\
    &\overset{\text{(a)}}{=} \int_{-n}^{n} p(x)\lambda(x) \underbrace{\left( \oint_\Gamma g_s(x - z) \, dz \right)}_{= \, 0 \text{ (by Cauchy's Theorem)}} dx = 0,
\end{align*}
where (a) is proved by Fubini's Theorem. Since $\Gamma$ was chosen arbitrarily, Morera's Theorem for analytic functions implies that $c_n(z) \ \text{is analytic } \forall \ n \in \mathbb{N}$. 

Next, we prove that the $\{c_n(z)\}_n$ are locally bounded. Let $z_0 \in S_\epsilon$, and let $\mathcal{U}_{z_0}$ be an open set around $z_0$ with a radius small enough such that $\overline{\mathcal{U}}_{z_0} \subset S_\epsilon$. We show that 
\begin{equation*}
    {|g_\nu(x-z)| \leq k_\epsilon g_\nu \left( x-\Re(z) \right), \quad \forall z \in \mathcal{U}_{z_0}}
\end{equation*}
where $k_\epsilon$ depends only on $z_0$. The proof relies mainly on some algebraic manipulations and is deferred to the appendix. It follows that 
\begin{align}
    \sup_{n \in \mathbb{N}, z \in \mathcal{U}_{z_0}} & |c_n(z)| 
    \leq \sup_{n \in \mathbb{N}, z \in \mathcal{U}_{z_0}} \int_{-n}^{n} p(x)\lambda(x) |g_\nu(x-z)| \, dx \notag \\
    &\leq \sup_{n \in \mathbb{N}, z \in \mathcal{U}_{z_0}} k_\epsilon \int_{-n}^{n} p(x)\lambda(x) g_\nu\left(x-\Re(z)\right) \, dx \notag \\
    &\leq k_\epsilon \, \sup_{z \in \mathcal{U}_{z_0}} c\left(\Re(z)\right) \notag \\
    &\leq k_\epsilon, \label{eq:kkkt}
\end{align}
where equation~\eqref{eq:kkkt} is true since the KKT conditions impose that $c(y) \leq 1$ for all $y \in \mathbb{R}$ according to Theorem~\ref{def:Berger}.
As such, $\{c_n(z)\}_{n \in \mathbb{N}}$ is a sequence of locally bounded, analytic functions, and since
\begin{equation*}
    c(z) = \lim_{n \to \infty} c_n(z)
\end{equation*}
by definition, this implies that $c(z)$ is analytic on $\mathcal{U}_{z_0}$ and therefore on $\mathcal{S}_\epsilon$ by virtue of Theorem~\ref{th:VP}.
\end{proof}

\begin{theorem}
\label{thr:mainresult}
     Let $X$ be some source with PDF $p(x)$ and $\E{\log(1 + |X|)} < \infty$. Consider the rate distortion problem defined in~\eqref{eq:problem}. Whenever $X$ does not contain a Cauchy component of scale $D$ (as per Definition~\ref{def:caucomp}), the optimal reconstruction  variable $Y$ is necessarily discrete and  $R(D)>R_L(D)$.

     Furthermore, if $X$ has finite absolute-moments of all orders, then the number of mass points of $Y$ is necessarily finite.
\end{theorem}

\begin{proof}
 Consider an optimal transitional probability distribution $q^*_{Y|X}(.|.)$ for $X$, i.e.,
\begin{equation*}
\mathsf{E}{_{P_X(\cdot) q^*_{Y|X}(\cdot|\cdot)} \left[ \log \frac{q^*_{Y|X}(Y|X)}{q_Y(\cdot)} \right]} = R(D),
\end{equation*}
where $q_Y(y) = \int \  dx \, q^*_{Y|X}(y|x)p(x)$.
Then, there exist some $\nu < 0$ (binding constraint) and $V_\nu \subseteq{R}$ that satisfy the three conditions in Theorem~\ref{def:Berger}. As such, the KKT conditions of optimality are given by:
\[
c(y) = \int dx \ p(x) \lambda(x) g_\nu(x - y) \,\, 
\begin{cases}
\le 1 & y \notin V_\nu \\
= 1 & y \in V_\nu,
\end{cases}
\]
where $g_\nu(x - y) = \pi^\nu \left[1+\left(\frac{x-y}{D}\right)^2\right]^\nu$ and where $V_\nu$ denotes the support of the optimal output distribution. Our goal is to show that if there exists some $y_0$ that is an accumulation point of  $V_\nu$, then $R(D) = R_L(D)$ where $R_L(D)$ is the SLB given in equation~\eqref{eq:cauchyslb}.

Assume that $V_\nu$ has an accumulation point $y_0$. Since $y_0 \in V_\nu, \  c(y_0) = 1$. Being analytic on $S_\epsilon$ and using the identity theorem~\cite{church}, $c(z) = 1, \forall z \in S_\epsilon$. In particular, $c(y) = 1, \forall y \in \mathbb{R}$ and hence
\begin{align}
     & \int dx \ p(x) \lambda(x) g_\nu(x-y) = 1, \quad \forall y \in \mathbb{R} \label{eq:necessary}\\ 
    \Longrightarrow \quad & F(\omega) \cdot \hat{g}_\nu(w) = \delta(\omega), \quad \forall \omega \in \mathbb{R}, \label{eq:convol}
\end{align} 
where $f(x) \triangleq p(x) \lambda(x)$, and where we used the distributional Fourier transform to write~\eqref{eq:convol}. For $\omega \in \mathcal{U}$ --an open set $\mathcal{U} \subset \mathbb{R} \setminus \{0\}$, the right-hand side of equation~\eqref{eq:convol} is zero. Hence, 
\[F(\omega)\cdot\hat{g}_\nu(\omega) = 0, \quad \forall \omega \in \mathcal{U}.\]

We show in Appendix~\ref{app:Fourierpositive} that $\hat{g}_\nu(\omega) > 0$, for all $\omega \in \mathbb{R} \setminus \{0\}$ and $\nu<0$. This implies that $F(\omega) = 0$ for $\omega \in \mathcal{U}$ for any $\mathcal{U} \subset \mathbb{R} \setminus \{0\}$. Consequently, $F(\omega)$ is supported on the point $\{0\}$. Since any  distribution supported at one point necessarily has the form~\cite[Theorem 6.25]{rudin1991functional}. 
\[F(\omega) = \sum_{\ell = 0}^{m} a_{\ell}\delta^{(\ell)}(\omega),\]
for some constants $\{a_{\ell}\}_{\ell}$, $m \in \mathbb{N}$, this implies, in the distributional sense, that $f(x)$ is a polynomial
\[f(x) = \lambda(x)p(x) =   \sum_{\ell=0}^{m} a_\ell x^{\ell}.\]

For such an expression of $p(x) \lambda(x)$, the necessary optimality condition given by equation~\eqref{eq:necessary} is impossible unless $\nu < -\tfrac{1}{2}$ since otherwise the integral will always diverge, given that $\lambda(\cdot)$ and hence $f(\cdot)$ is not zero. Since $\nu < -\tfrac{1}{2}$, $g_\nu(x - y)$ is integrable, and equation~\eqref{eq:necessary} can be rewritten as follows
\begin{align}
     & \int dx \,  g_\nu(x-y)  \left(p(x) \lambda(x) - C\right) = 0, \quad \forall y \in \mathbb{R} \notag\\ 
    \Rightarrow{}&  \hat{g}_\nu(w) \cdot \mathcal{F}\mathcal{T}\left(p(x)\lambda(x) - C\right)(\omega) = 0, \quad \forall \omega \in \mathbb{R}, \label{eq:convol1}
\end{align} 
where 
\begin{equation*}
    \frac{1}{C}  \triangleq \int g_\nu(r)\,dr =   \int_{-\infty}^{\infty}\pi^\nu \left[ 1+\left(\frac{r}{D} \right)^2\right]^\nu \, dr.
\end{equation*}

Since, and as shown in Appendix~\ref{app:Fourierpositive}, $\hat{g}_\nu(\omega) > 0$ for all $\omega \in \mathbb{R}$ when $\nu < -\tfrac{1}{2}$, equation~\eqref{eq:convol1} implies that
\begin{align}
     &\mathcal{F}\mathcal{T}\left(p(x)\lambda(x) - C\right)(\omega) = 0, \quad \forall \omega \in \mathbb{R} \notag \\
    \Longrightarrow \quad & \, p(x)\lambda(x) - C = 0, \quad a.e. \notag \\
    \Longrightarrow \quad & \, p(x)\lambda(x) = C, \notag \quad a.e.
\end{align}

To finish the proof, we note that
\begin{equation*}
\label{eq:SLBB}
    p(x)\lambda(x) = C 
    \implies p(x) = \int q(y) \left[ \frac{g_\nu(x - y)}{\int g_\nu(r) \ dr} \right] dy,
\end{equation*}
which is exactly the condition stated in Theorem~\ref{th:SLB} -
implying that $X$ attains the SLB and $X$ necessarily contains a Cauchy component of scale $D$ according to Lemma~\ref{lem:lemCauchySLB}. This finishes the first part of the proof. 

Whenever $X$ has finite absolute-moments of all orders, it cannot contain a Cauchy component of scale $D$ (otherwise $\E{|X|}=\infty$), and hence the reconstruction variable is discrete. We show next that the number of mass points of $Y$ is necessarily finite. Assume for the sake of contradiction that their number is infinite. Let the optimal $Y^*$ be supported on $\{y_\ell\}_{\ell \in \mathbb{Z}}$ with corresponding non-zero probability masses $\{p_\ell\}_{\ell \in \mathbb{Z}}$. In this case, the expression of $\lambda(x)$ given in Theorem~\ref{def:Berger} reduces to 
\begin{equation}
\lambda(x) = \left[\sum_{\ell \in \mathbb{Z}} p_\ell \, g_\nu(x - y_\ell)\right]^{-1} < \, \left[p_k \, g_\nu(x - y_k)\right]^{-1},
\end{equation}
for any fixed $k \in \mathbb{Z}$. This implies
\begin{eqnarray*}
c(y) &=& \int dx \, p(x) \lambda(x) g_\nu(x - y) \\
&<& \int dx \, p(x)  \left[p_k \, g_\nu(x - y_k)\right]^{-1} g_\nu(x - y)
\end{eqnarray*}
Consider $\lim_{|y| \to \infty} c(y)$. We get
\begin{align}
&\lim_{|y| \to \infty} c(y) \nonumber\\
&\leq  \lim_{|y| \to \infty} \int dx \, p(x)\left[p_k g_\nu(x - y_k)\right]^{-1} g_\nu(x - y) \nonumber\\
&= \int dx \, p(x)\left[p_k g_\nu(x - y_k)\right]^{-1} \lim_{|y| \to \infty} g_\nu(x - y) \label{eq:DCT}\\
&= 0, \label{eq:sneg}
\end{align}
where equation~\eqref{eq:sneg} is due to $\lim_{|y| \to \infty} g_\nu(x - y) = 0$ since $\nu < 0$. Equation~\eqref{eq:DCT} is justified by the dominated convergence theorem since $g_\nu(x - y) \leq \pi^\nu$ and since 
\begin{equation*}
\int dx \, p(x)\left[g_\nu(x - y_k)\right]^{-1} < \infty,
\end{equation*}
under the finite absolute-moments condition.

Since the mass points are not accumulating and their number is infinite, they should necessarily grow arbitrarily large. Hence, there exists an $k^*$ for which the mass point $y_{k^{*}}$ satisfies $c(y_{k^{*}}) < 1$ according to equation~\eqref{eq:sneg}. This violates the necessary and sufficient KKT conditions which state that $c(y_{k^{*}}) = 1$. Hence, the assumption of an infinite number of mass points is not valid, and $Y$ is discrete with finitely many mass points.  
\end{proof}

\section{conclusion}
We considered the rate-distortion function of a source \(X\) under a fidelity measure referred to as the \textit{Cauchy} fidelity measure. We proved that the optimal reconstruction variable \(Y\) is necessarily discrete, except possibly when \(X\) contains a Cauchy component of scale \(D\), in which case the SLB is achieved with equality. It is also immediate from the proofs of Lemma~\ref{lem:lemCauchySLB} and Theorem~\ref{thr:mainresult} that whenever $X$ contains a Cauchy component of scale larger than $D$, the optimal reconstruction variable $Y$ is necessarily continuous. Furthermore, under a finite absolute-moment condition on \(X\), we showed that \(Y\) is discrete with a finite number of mass points. These results extend the well-known result for a Gaussian source under the MSE distortion measure, as well as the more recent result for a Gamma source under the Itakura-Saito distortion measure.

\begin{appendices}
    \section{Inequality for Local Boundedness}
\label{app:kernel_bounds}
\subsection*{Claim.}
Let $z_0 = u_0 + i v_0 \in \mathcal{S}_\epsilon$ and let $\mathcal{K} \subset \mathcal{S}_\epsilon$ be a compact neighborhood of $z_0$. There exists a finite constant $k_\epsilon < \infty$ such that for all $z = u + iv \in \mathcal{K}$ and all $x \in \mathbb{R}$,
\begin{equation}
\label{eq:bdstrip}
|g_\nu(x-z)| \le k_\epsilon \cdot g_\nu(x-u),
\end{equation}

\begin{proof}
Let $z = u + iv \in \mathcal{K}$. Since $\mathcal{K}$ is compact and contained in $S_\epsilon$, $\exists \  v_{\max} \in \mathbb{R}$ such that $|v| \le v_{\max} < \epsilon$ for all $z \in \mathcal{K}$.

Writing $x - z = (x - u) - iv$, we can show that:
\begin{align*}
&\left|1 + \left(\frac{x-z}{D}\right)^2\right|^2\\ 
&> \left(1 + \left(\frac{x-u}{D}\right)^2\right)^2 - \left(1 - \left(1 - \frac{v^2}{D^2}\right)^2\right).
\end{align*}
Since $g_\nu(x - u) = \pi^\nu \left(1+\left(\frac{x-u}{D}\right)^2\right)^\nu$, we can write: 
\begin{align*}
    \frac{|g_\nu(x-z)|^{\frac{2}{\nu}}}{g_\nu(x-u)^{\frac{2}{\nu}}} &> 1 - \frac{\left(1 - \left(1 - \frac{v^2}{D^2}\right)^2\right)}{\left(1 + \left(\frac{x-u}{D}\right)^2\right)^2}\\
    &\geq \left(1 - \frac{v^2}{D^2}\right)^2 \geq \left(1 - \frac{\epsilon^2}  {D^2}\right)^2 \\
    &\triangleq k_\epsilon^{{\frac{2}{\nu}}},
\end{align*}
where $k_\epsilon = \left(1 - \frac{\epsilon^2}{D^2}\right)^{\nu}$. This proves equation~\eqref{eq:bdstrip} since $\nu < 0$. 
\end{proof}

\section{Positivity of the Fourier Transform}
\label{app:Fourierpositive}
\subsection*{Claim.}
If $\nu<0$, then 
\begin{equation*}
    \hat{g}_\nu(w) = \int_{-\infty}^{\infty} g_\nu(x)e^{-iwx}\,dx \ >0, \forall \ w \in \mathbb{R} \setminus \{0\}.
\end{equation*}

Moreover, whenever $\nu < -\tfrac{1}{2}$, $\hat{g}_\nu(0) > 0$. 
\begin{proof}
\begin{align*}
    \hat{g}_\nu(w) 
    &= \pi^{\nu} \int_{-\infty}^{\infty} e^{-iwx} \left(1 + \left(\frac{x}{D}\right)^2\right)^\nu dx
\end{align*}
Starting with the identity \cite[8.432.5]{zwillinger2014table}
\begin{align*}
K_\alpha(|w|) &= \frac{\Gamma\left(\alpha + \frac{1}{2}\right) 2^\alpha}{|w|^\alpha \Gamma\left(\frac{1}{2}\right)} \int_0^\infty \frac{\cos(wx) \, dx}{(1 + x^2)^{\alpha + \frac{1}{2}}}, \ \alpha \geq -\frac{1}{2}
\end{align*}
or equivalently 
\begin{align*}
    K_{-\nu-\frac{1}{2}}(|w|) &= \frac{\Gamma\left(-\nu\right) 2^{-\nu-\frac{1}{2}}}{|w|^{-\nu-\frac{1}{2}} \sqrt{\pi}} \int_{0}^{\infty} \cos(wx)(1 + x^2)^{\nu} \, dx, \ \notag \\
    &=\frac{1}{2}\frac{\Gamma\left(-\nu\right) 2^{-\nu-\frac{1}{2}}}{|w|^{-\nu-\frac{1}{2}} \sqrt{\pi}} \int_{-\infty}^{\infty}e^{-iwx}(1 + x^2)^{\nu} \, dx, \ \label{eq:sinOdd} \\ (\nu \leq 0) 
\end{align*}
where $K_a(\cdot)$ is the modified Bessel function of the second kind, one directly obtains via a simple change of variables that
\begin{equation}
    \hat{g}_\nu(w)= \frac{2\pi^{\nu+\frac{1}{2}} D}{\Gamma(-\nu)} K_{-\nu - 1/2}(|w|D) \left(\frac{|w|D}{2}\right)^{-\nu - 1/2}.
\end{equation}
Whenever $w \neq 0$, $K_a(|w| D) > 0$, for any $a \geq -\frac{1}{2} $, and since $\Gamma(-\nu) > 0$ for $\nu <0$, we get $\hat{g}_\nu(w) > 0$ $\forall w \neq 0$.

For $w = 0$, whenever $\nu < -\tfrac{1}{2}$, we use the integral expression
\begin{align*}
\hat{g}_\nu(0) &= \int_{-\infty}^{\infty} \pi^\nu \left(1 + \left(\frac{x}{D}\right)^2\right)^\nu \, dx \\
&= D \, \pi^\nu  \int_{-\infty}^{\infty} (1 + u^2)^\nu \, du \\
&= D \, \pi^{\nu+\tfrac{1}{2}} \frac{\Gamma\left(-\nu - \frac{1}{2}\right)}{\Gamma(-\nu)} > 0 \quad \text{for } \nu < -\frac{1}{2}.
\end{align*}

\end{proof}
\end{appendices}

\section*{acknowledgment}
The authors acknowledge that the result~\cite[Theorem 6.25]{rudin1991functional} that was used in the proof of Theorem~\ref{thr:mainresult} was found by ChatGPT. The main ideas in this paper, the technical content, the derivations, along with the results and conclusions, were produced by the authors. 

\bibliographystyle{ieeetr}
\bibliography{bibliography.bib}
\end{document}